# Wearable haptic feedback for medical and combat medic training: a critical review of sensing, actuation and validation

Ramisa Anan, Rohan Devikoppa Shreedhara, James Maas, Sumedh Vizarsu Yeshwanth Krishna

Florida Atlantic University, Boca Raton, Florida, USA

## Abstract

Wearable haptic interfaces offer a potential means of supplementing visual medical simulation with task-relevant touch cues, yet advances in flexible sensors and actuators do not establish that these systems reproduce clinically meaningful sensations or improve procedural skill transfer. This critical narrative review integrates selected literature on tactile and force sensing, wearable actuation, virtual reality training and physiological signal characterization. We distinguish component demonstrations from integrated interfaces and educational validation, and compare candidate technologies against requirements for palpation, pulse recognition, tissue discrimination and simulated puncture. The synthesis identifies trade-offs among spatial localization, sustained force, dynamic stimulation, conformability, calibration and portability. We propose a task-to-cue framework that links reference measurements to rendering targets and independent validation endpoints. Evidence for portable, fingertip-level systems in combat medic training remains insufficient to establish clinical equivalence or training effectiveness. Future work should prioritize reproducible calibration, multimodal integration, controlled task-level evaluation and assessment of retention and transfer. This framework provides engineering priorities without assuming that any reviewed device has been validated for field deployment.

## 1 Introduction

Medical simulation permits repeated practice of procedures in a controlled environment. Visual and auditory representations, however, cannot directly reproduce the mechanical interaction between a clinician and tissue. Palpation, identifying landmarks, sensing a pulse and recognizing changes in resistance during instrument insertion involve different combinations of cutaneous and kinesthetic information. A useful wearable interface must reproduce or communicate the relevant information rather than merely increase immersion.

Prior surveys have examined haptics in robot-mediated surgery and the integration of immersive technologies into surgical training [2, 19]. Abayazid’s recent review emphasizes the informative content and clinical relevance of feedback rather than physical reproduction alone [1]. Our contribution is deliberately narrower: mapping specific freehand medical training tasks onto reference measurements, wearable rendering constraints, and staged evaluation endpoints. These domains provide important evidence but often involve instrument-mediated or workstation-based interfaces. A wearable glove intended for direct hand contact creates additional constraints: the interface must accommodate movement, maintain contact with the skin and produce distinguishable cues while limiting encumbrance. A device that accurately detects contact does not necessarily render that contact to the user.

This review focuses on the relationship between medical task requirements and wearable engineering choices. Its contribution is a requirements-to-validation framework that separates sensing, rendering, and evaluation, emphasizing the distinction between technical feasibility and demonstrated educational benefit. Combat medic training is treated as a motivating use case, not evidence of military adoption or a claim of clinical readiness.

## 2 Review approach and scope

This article is a critical narrative synthesis, not a systematic review or meta-analysis. The starting corpus was the literature assembled for the authors’ Hacking for Defense project. For this revision, selected references relevant to wearable sensing, haptic actuation, physiological measurement and medical simulation were retained, while general vendor and news sources were excluded from the core synthesis. On 10 December 2026, a targeted update used web-indexed publisher and PubMed records with combinations of haptic feedback, wearable glove, fingertip, medical simulation, surgical training, skill transfer, randomized trial, and 2025/2026. Additional peer-reviewed studies were purposively selected for direct relevance to wearable engineering or clinical training outcomes; five were added. Bibliographic identities were checked against public scholarly records. This was not an exhaustive database search. Studies were considered according to their relevance to the task-to-cue framework. The original project did not provide a reproducible search log or complete screening record; therefore, no database coverage, record counts, formal risk-of-bias assessment or claim of exhaustive retrieval is asserted.

The synthesis groups evidence into component studies, integrated wearable demonstrations, and medical training literature. It evaluates what a study establishes, what remains untested for the target medical task, and what engineering data would enable comparison. Differences in test conditions, devices and outcome definitions prevent a defensible pooled effect estimate. Numerical thresholds are not generalized across studies without comparable measurement conditions.

Three questions guide the review: (1) Which wearable sensing and actuation mechanisms can represent medically relevant touch cues? (2) What engineering trade-offs constrain their use in portable simulation? (3) What validation pathway is needed before claims of educational effectiveness or skill transfer can be supported?

## 3 Biomedical task requirements

### 3.1 Cutaneous and kinesthetic information

Cutaneous feedback includes localized pressure, vibration, skin deformation and tangential interaction. Kinesthetic feedback concerns resistance and motion of joints and limbs. Although the two are complementary, a compact vibrotactile actuator cannot by itself reproduce sustained mechanical resistance. Conversely, an exoskeletal force display may constrain finger motion without delivering fine surface texture. The cue required should determine the mechanism rather than the availability of a preferred actuator.

### 3.2 Palpation and tissue discrimination

Palpation requires a relationship between applied force, deformation and perceived resistance. Tissue response depends on geometry, loading direction, boundary conditions and rate of loading; an isolated stiffness value is insufficient to define the experience. Ultrasound elastography describes tissue mechanical properties through different measurement approaches [21], but these measurements cannot be directly translated into fingertip force without a contact model. A calibration protocol should record force-displacement curves, contact area and loading speed using an appropriate reference phantom.

### 3.3 Pulsatile cues and dynamic events

Pulse recognition involves time-varying mechanical signals. Photoplethysmography describes optical blood-volume variation rather than direct tactile pressure; it can assist temporal characterization but does not establish a mechanical rendering amplitude [17]. Pressure-sensor research provides a complementary route to waveform measurement [11]. A wearable simulator should preserve relevant temporal distinctions and report the relation between the source waveform and the actuator output. Puncture-like events similarly require a transient change in resistance; vibration may indicate an event but should not be described as equivalent to tissue penetration without validation. Table 1 summarizes the proposed cue requirements and evaluation endpoints.

**Table 1. Haptic cue requirements for medical simulation tasks.**

| Task | Cue to represent | Suggested reference | Evaluation endpoint |
| --- | --- | --- | --- |
| Landmark palpation | Spatial position and local compliance | Instrumented anatomical phantom | Localization error, identification accuracy |
| Tissue discrimination | Force-displacement behavior and texture | Controlled indentation and surface samples | Discrimination accuracy; force error |
| Pulse recognition | Temporal waveform and distinguishable amplitude | Calibrated pressure waveform | Detection and rate estimation error |
| Simulated puncture | Resistance followed by transient release | Instrumented procedure phantom | Event detection; timing and force error |

## 4 Tactile sensing and physiological characterization

Flexible tactile sensors have been developed using piezoresistive, capacitive and other transduction mechanisms [15, 22, 24]. For simulation, the key question is not simply sensitivity but whether the sensor provides stable measurements over the relevant operating range. Sensor placement, bending, hysteresis, environmental conditions and repeated loading can change the mapping between electrical output and force. An array can provide spatial information but increases interconnect, readout and calibration complexity.

Capacitive sensors can support compact contact measurement, including dual-mode designs [14]; the published dual-mode prototype reported a 0–200 kPa measurement range and sensitivity of 0.464% per kPa in its specified test configuration [14]. These figures characterize a sensor rather than a tactile feedback system; parasitic capacitance and changes in geometry must be considered. Piezoresistive devices may offer straightforward signal acquisition, but calibration should account for drift and repeatability. Force/tactile sensor architectures from robotics [5] provide useful measurement concepts without establishing comfort or performance on a moving human hand. Micro- and nano-engineered arrays can improve integration and density [22], although fabrication scale alone does not determine effective spatial resolution once a glove is assembled. Wang et al. additionally identify manufacturing precision and interchannel crosstalk as challenges for dense arrays [22].

A reference measurement system and the wearable sensing subsystem should be evaluated separately. The former establishes a reproducible target; the latter estimates user interaction. Where an actuator mechanically couples to a colocated sensor, the measured signal may include feedback from the actuator itself. Synchronization and identification of this coupling are necessary before closed-loop control can be interpreted.

# 5 Wearable actuation mechanisms

## 5.1 Mechanical, fluidic and skin-mounted interfaces

Soft robotic gloves have been explored for kinesthetic feedback [10]. Jadhav et al. demonstrated their pneumatic glove in a virtual piano task and collected exploratory feedback from colleagues; clinical training effectiveness was not established. Fluidic and hydraulic systems can apply mechanical stimulation, as illustrated by integrated sensing and hydraulic feedback research [12]. The trade-off is system complexity: reservoirs, pumps, tubing, power supplies and control elements should be included in the assessment of portability. Evaluating only the mass of the hand-mounted assembly understates system burden.

Skin-attached patches and stretchable actuators offer routes to localized stimulation without rigid assemblies [4, 9, 26]. Their value for medical simulation depends on attachment stability, output under bending and repeated donning. A comfortable patch that communicates a short dynamic cue may still be inadequate for prolonged palpation. Conversely, mechanical restriction that improves force rendering may reduce the natural range of hand movement.

## 5.2 Piezoelectric, vibrotactile and electrotactile stimulation

Piezoelectric stimulation is represented in integrated glove research [27]. Thin actuators can support localized dynamic feedback, but displacement, driver requirements and mechanical mounting determine usable output. Vibrotactile stimulation can communicate event timing or texture-related differences without recreating static compliance. Electrovibration experiments also show that frictional feedback depends on sliding speed [3], reinforcing the need to calibrate texture cues under representative dynamic contact conditions. Electrotactile textile gloves offer an alternative means of producing cutaneous cues [23]; perceptual variability and electrode contact must be characterized, and electrical safety requires independent consideration.

Thermal wearables address another sensory modality [18]. Temperature is relevant when a target task requires thermal discrimination, but adding it to all tasks would increase system complexity without demonstrated benefit. Thermal output, contact conditions and response time should be assessed separately from mechanical cue fidelity. Table 2 compares the potential contributions and limitations of the actuation mechanisms.

**Table 2. Comparison of wearable haptic actuation mechanisms.**

| Mechanism | Potential contribution | Principal limitations |
| --- | --- | --- |
| Soft robotic / fluidic [10, 12] | Mechanical resistance or deformation | External hardware, response dynamics, integration burden |
| Piezoelectric / vibration [27] | Localized dynamic or event cues | Limited sustained resistance; mounting and driver constraints |
| Skin-mounted stretchable [4, 9, 26] | Conformal localized stimulation | Attachment, durability, output under deformation |
| Electrotactile [23] | Lightweight cutaneous cues | Contact variability; safety; no direct mechanical resistance |
| Thermal [18] | Temperature-related cues | Response time, power and thermal safety |

## 6 Integrated gloves and simulation evidence

Zhu et al. demonstrated a glove interface combining sensing and haptic feedback for virtual and augmented interactions [27]. Shor et al. investigated changes to a glove interface intended to improve realism, performance and comfort [20]. A fingernail-mounted system reported 1.55 g per finger and rendered grip, collision and sliding cues in virtual manipulation [25]. This demonstrates a promising strategy for leaving the fingerpad unobstructed, but the reported finger-mounted mass is not equivalent to total system mass. The authors also identify localized string contact and cable-related movement restrictions as limitations [25]. These studies illustrate that integration and fit matter alongside actuator specifications. They do not demonstrate equivalence to tissue contact or successful transfer to a medical task.

Bidirectional interfaces integrating multimodal sensing and feedback [7] provide a useful basis for closed-loop design. The central engineering issue is how to map a measured interaction to stimulus output while maintaining stability and reducing delay. An interface may be technically capable of sensing and rendering several modalities but still fail to communicate the specific distinctions a trainee must learn.

The medical simulation literature offers a different evidence layer. Reviews of robot-mediated surgery, temporal bone surgery simulation and basic surgical skills training [2, 16, 19] establish the relevance of haptics to medical interaction and training research. However, evidence from a device-specific surgical task should not be extrapolated directly to freehand palpation, field medicine or a different learner population. A study reporting perceived realism does not alone establish retention or transfer. In a randomized study of 12 surgical residents, Gomez et al. reported reduced adjusted subjective workload during later simulated procedures and the aggregate live surgical procedures following training with instrument vibration feedback [8]. The small sample and instrument-mediated setting limit generalization to wearable gloves. In contrast, Felten et al. randomized patients to lumbar puncture performed by students trained with AR and haptics or traditional teaching; success rates were comparable (46.4% versus 40.0%, $p = 0.9$) [6]. The trial does not establish superiority, nor can the independent effect of haptics be isolated from the combined simulation intervention. The authors note the absence of a comparator receiving an equivalent additional training session without the AR and haptic equipment [6]. Lim et al. reviewed nine AR surgical training studies involving 324 participants and identified heterogeneous retention and transfer findings, including no significant primary outcome difference in the sole intraoperative transfer study [13]. Together, these reports support separating task-specific feasibility, perceived workload, procedural success, and transfer as distinct endpoints. Table 3 summarizes the evidence and remaining gaps for the target application.

**Table 3. Evidence and limitations of existing haptic technologies.**

| Evidence example | What it establishes | What remains unestablished for the target application |
| --- | --- | --- |
| Zhu et al. [27] | Integrated glove interface for VR/AR | Validated tissue mechanics and medic learning outcomes |
| Shor et al. [20] | Importance of glove interface design | Task-specific clinical fidelity |
| Youn et al. [26] | Skin-attached haptic interface | Whole-hand integration and medical task transfer |
| Xu et al. [23] | Electrotactile textile approach | Mechanical equivalence and task-specific safety |
| Feng et al. [7] | Bidirectional sensing and feedback | Medical calibration and educational retention |
| Sanfilippo et al. [19] | Review of immersive surgical skills training | Portable glove-specific performance across medic tasks |
| Xu et al. [25] | 1.55 g per finger; grip and vibration rendering | Medical fidelity; total equipment burden |
| Gomez et al. [8] | Randomized trial; reduced adjusted workload | Small sample; not a freehand glove |
| Felten et al. [6] | Randomized clinical evaluation; similar puncture success | Combined intervention; no independent haptic effect |
| Lim et al. [13] | Nine studies on retention and transfer | Heterogeneous outcomes; sparse operative evidence |

# 7 Critical synthesis

## 7.1 Component performance is not system fidelity

Reported sensor sensitivity, actuator displacement and force capacity are measured under particular test conditions. The usable output of an assembled device may differ because of garment tension, curvature, contact geometry and movement. Comparing an actuator displacement with a sensor pressure resolution would conflate different physical quantities. A common reporting framework should therefore specify units, loading conditions, calibration methods, uncertainty and whether the value describes a component or an assembled system.

### 7.2 Portability is a system requirement

Portable use motivates minimizing total equipment burden, set-up time and movement restrictions. A lightweight glove linked to a large external controller may not satisfy this requirement. Evaluation should report total mass, hand-mounted mass, battery operating conditions, external connections and maintenance needs. These variables are not substitutes for fidelity but define the practical conditions under which fidelity can be achieved.

### 7.3 Clinical relevance requires a hierarchy of evidence

A candidate technology should progress from bench characterization to perception experiments, simulated task performance and finally retention and transfer testing. A laboratory demonstration of a recognisable stimulus establishes feasibility, not educational efficacy. A user preference rating describes experience but does not necessarily predict skill acquisition. Clinical or operational claims require evidence at the corresponding level.

## 8 Proposed task-to-cue engineering framework

We propose a conceptual workflow with five stages: define the clinical training task; characterize its relevant physical cues using a reference measurement; select and calibrate the sensing and actuation mechanisms; implement a simulator mapping; and validate the resulting system independently. This is a design synthesis, not a tested prototype. It does not claim that the H4D team fabricated hardware, measured clinical thresholds or conducted a human-subject experiment.

For each task, define a target signal with appropriate units and conditions. For a palpation task, the target may include a force-displacement profile; for a pulse task, a time series; for a puncture event, a force transition. Map these targets into the device output range while retaining the distinctions relevant to the task. If the intended output is a symbolic cue rather than physical reproduction, this should be stated and evaluated as such.

An implementation could use a simulation engine to calculate contact and identify the intended sensation. A controller would translate that input into an actuator command, while measured output could be used to estimate rendering error. The rendering layer should not be assumed to capture tissue mechanics unless validated against a physical reference. Software-only simulation can verify interaction logic and command generation but cannot verify the sensation delivered to skin. Table 4 outlines the proposed validation stages and their interpretation.

**Table 4. Proposed validation framework for wearable haptic interfaces.**

| Validation stage | Measurements | Interpretation |
| --- | --- | --- |
| Bench testing | Output range, response time, drift, repeatability, uncertainty | Technical capability under reported conditions |
| Integrated device | End-to-end latency, calibration error, power, mass, range of motion | System-level feasibility |
| Perception | Detection and discrimination; comfort | Whether intended cues can be perceived |
| Training | Task accuracy, errors, completion time; controlled comparator | Task-specific learning performance |
| Retention and transfer | Delayed assessment and independent physical simulation | Evidence of learning beyond the interface |

## 9 Limitations and future research

The narrative selection of sources may omit relevant studies, including recent work, and does not quantify selection bias. This article does not independently reproduce the performance measurements in the selected studies. Heterogeneous experimental conditions preclude quantitative ranking of devices. The proposed framework is intended to guide comparative assessment, not identify a clinically validated optimum.

Future studies should report reference signal acquisition, calibration and uncertainty, compare multimodal interfaces against simpler alternatives, and document adverse effects and usability. Controlled training studies should preregister outcomes where appropriate, account for practice effects, and distinguish immediate task improvement from retention and transfer. Evaluation involving participants or clinical measurements should proceed only with appropriate institutional approvals and safety oversight.

## 10 Conclusion

Flexible sensing, conformal actuation and integrated wearable interfaces provide a promising engineering basis for medical simulation. The principal unresolved issue is the connection between component capabilities and medically meaningful, validated touch cues. A task-to-cue approach distinguishes reference characterization, rendering and educational assessment, enabling comparisons that reflect both technical and training requirements. Portable combat medic training remains a motivating application that requires dedicated validation before claims of operational readiness can be made.

## Declarations

Funding: No funding was received for the preparation of this manuscript.

Competing interests: The authors declare no competing interests.

Author contributions: Ramisa Anan and Rohan Devikoppa Shreedhara reviewed the literature and drafted the literature review sections. James Maas integrated the individual contributions and prepared the manuscript. Sumedh Vizarsu Yeshwanth Krishna reviewed the manuscript.

Ethics approval and consent: This manuscript is a literature review; no new participant data are reported.

Data availability: No new datasets are reported; the reviewed literature is cited.